# Potential of Secondary Electron Electron Beam-Induced Current (SEEBIC) for the Nanoscale Characterization of Supported and Porous Catalyst Materials

Nathalie Claes[1], Evgenii Vlasov[1], Robin Girod[1], Adrien Moncomble[1], Bas den Hartigh[2], Jochem van de Minkelis[2], Hendrik Van Dessel[3], Dirk E. De Vos[3], Matteo Monai[2], Bert M. Weckhuysen[2], Jo Verbeeck[1,*], Sara Bals[1,*]

[1] EMAT and NANOlight Center of Excellence, University of Antwerp, 2020 Antwerp, Belgium.

[2] Institute for Sustainable and Circular Chemistry, Department of Chemistry, Faculty of Science, Utrecht University, 3584 CG Utrecht, The Netherlands.

[3] Centre for Membrane Separations, Adsorption, Catalysis and Spectroscopy for Sustainable Solutions (cMACS), KU Leuven, 3001 Leuven, Belgium.

## Abstract

Catalytic performance is intrinsically linked to the three-dimensional organization of active phases, including their size, morphology, spatial distribution, accessibility, and interaction with the support. Transmission electron microscopy (TEM) and scanning transmission electron microscopy (STEM) are indispensable tools for characterizing catalyst materials at the nanoscale, but conventional electron microscopy images primarily provide only two-dimensional (2D) projections of complex three-dimensional (3D) structures. This can make it difficult to directly resolve surface morphology, or structural features that overlap in projection. Access to this information is particularly important for supported and porous catalysts, where the 3D arrangement of active phases can determine their accessibility and catalytic behavior. Although secondary-electron (SE) imaging is traditionally associated with scanning electron microscopy (SEM), related information can also be obtained in a scanning transmission electron microscope (STEM), which offers the potential to combine surface-sensitive information with the high spatial resolution of STEM. In particular, secondary-electron electron-beam-induced current (SEEBIC) exploits the electrical current associated with secondary-electron emission to provide a surface-sensitive imaging signal, and enables to visualize nanoscale morphology and structural features that are difficult to access using conventional STEM. Here, we demonstrate the potential of SEEBIC for nanoscale characterization of catalyst materials across two challenging materials classes: supported catalysts and porous materials. For supported catalysts, SEEBIC enables the characterization of the size, morphology, position, and spatial distribution of catalyst particles. For porous materials, we demonstrate its ability to distinguish particles located on the external porous surface from those situated within the pore structure, and we investigate its potential for probing the architecture of surface-accessible pores. These results highlight SEEBIC as a powerful complementary approach to conventional electron microscopy methods, providing access to 3D structural information that is otherwise difficult to resolve in complex material systems.

## Keywords

Secondary electron electron beam induced current, SEEBIC, electron microscopy, supported catalysts, porous materials, zeolites

## Introduction

Catalyst materials play a crucial role in chemical processes, particularly in the industrial manufacturing of chemicals, fuels and materials, as well in sustainable energy technologies that reduce greenhouse gas emission.[1] For example, catalysts are essential in ammonia synthesis via the Haber–Bosch process[2], $CO_2$ reduction,[3] and emission control through three-way catalytic converters in automobiles[4]. Catalysts encompass a wide range of material systems, including metals, metal oxides, enzyme-based biocatalysts, porous materials such as zeolites, and supported catalysts in which active phases are dispersed on oxide supports.

The catalyst materials provide specific surface active sites where reactants can adsorb, react and desorb as products, enabling alternative pathways with lower activation energies.[1] Among these, supported catalysts and zeolites are particularly important because they allow for precise control over the accessibility and environment of the active sites.

The performance of a catalyst, in particular its activity, selectivity and stability, is not only strongly influenced by the intrinsic properties of the active catalyst material, but also by its interactions with the support. One of the most critical parameters in the catalyst design corresponds to metal nanoparticle size, shape, and spatial distribution.[5] Since catalytic reactions occur at the surface, the size of catalyst particles directly influences the number of accessible active sites available for chemical reactions. When metal nanoparticle size decreases, the surface-to-volume ratio increases significantly, leading to enhanced catalytic activity. This effect becomes particularly important at the nanoscale, where a large fraction of atoms is located at the surface.

Beyond metal nanoparticle size and shape, their spatial distribution critically influences the performance of the catalyst system. Often, catalytic nanoparticles are dispersed on an oxide support to improve the dispersion and prevent particle agglomeration or sintering. Interparticle distance, dispersion homogeneity and preferential anchoring at specific surface facets determine not only the number of accessible active sites but also particle–particle interactions and ultimately the activity, selectivity, and stability of the catalyst. The support can furthermore modify the catalyst’s electronic and chemical properties through, *e.g.* metal-support interactions.[6]

These structure-performance relationships are equally pronounced in structurally defined supports, such as zeolites. Zeolites owe their unique catalytic properties to their well-defined microporous structures (< 2 nm), high surface area and tunable acidity[7], yielding them effective in shape-selective catalysis. Although zeolites possess intrinsic catalytic activity due to their acidic active sites, incorporating metallic nanoparticles introduces complementary metal functionality. The resulting bifunctional catalyst combines the acid-catalyzed reactions of the zeolite with the hydrogenation/dehydrogenation activity of for example Pt, often leading to enhanced activity, selectivity, and catalytic performance through synergistic interactions.[8] In these systems it is important to characterize the size and the position of the metallic nanoparticles.

Larger metallic catalyst particles will remain at the external surface of the zeolites and can more easily agglomerate and deactivate under reaction conditions. In contrast, particles that are sufficiently small may enter the pores of the zeolites, and hence are protected against sintering under reaction conditions, enhancing the catalytic performance and lifetime. Such particles may also interact with molecules within the zeolite pores, improving the selectivity and limiting unwanted side reactions.

Therefore, understanding the position of catalyst nanoparticles with respect to a zeolite matrix is essential for optimizing catalytic selectivity, efficiency and durability. However, the presence of only micropores (< 2 nm) in zeolite frameworks results in difficulties when such materials are used for the conversion of polymers,[9] as bulky polymer chains cannot reach the active sites of the catalyst material. Therefore, combined micro- and mesoporous materials, such as SBA-15, can be considered.[9]

SBA-15 has a highly ordered mesoporous (4-30 nm) structure and is thermally stable, which makes it therefore suitable for *e.g.* pyrolysis reactions where high temperatures are applied.[9–12]

However, SBA-15 is a non-acidic, consequently non-catalytic material and therefore often used as support for catalyst particles. Nevertheless, acidic sites can be introduced by for example incorporating sulfated zirconia into the SBA-15 framework.[13,14]

Besides mesopores, SBA-15 often contains micropores in the walls of the SBA-15 mesopores arising from the penetration of the surfactants during synthesis or after template removal by calcination.[15,16] These micropores are often overlooked and neglected. The calculation of micropore distribution in SBA-15 from nitrogen adsorption isotherms is complicated[15] and visualization of the micropores is extremely challenging. Since the wall microporosity produces only a small reduction in projected mass-thickness in High Angle Annular Dark Field Scanning Transmission Electron Microscopy (HAADF-STEM) and lacks long-range order, it is expected to generate only weak image contrast compared with the ordered mesopore channels. However, neglecting microporosity may lead to an incomplete or misleading interpretation of adsorption processes. Both microporous and mesoporous structures should therefore be systematically characterized.

A comprehensive characterization of catalyst materials therefore requires simultaneous investigation of particle size, morphology, spatial distribution and porosity, ideally with nanoscale resolution and sufficient throughput to obtain statistically meaningful datasets. Achieving all these capabilities with a single electron microscopy approach, however, remains challenging. While electron microscopy is a preferred tool to investigate catalytic nanoparticles, achieving the combination of high resolution and statistical representativity is challenging and depends strongly on the specific characterization technique used.

Scanning electron microscopy (SEM) is widely used to examine the morphology of catalysts by the detection of secondary electrons (SE).[17–19] Secondary electrons are low-energy electrons (<50 eV) ejected from the sample during inelastic interactions with the primary electron beam.[20,21] SEs originate from the near-surface region of the sample and therefore carry topographical information. Although SEM provides high-throughput information on surface morphology and topography, resolving the smallest nanoparticles, particularly those embedded within complex porous structures or supported on oxide materials, can remain challenging. This limitation depends on factors such as the electron-probe size, signal-generation mechanisms, and specimen geometry.[22,23]

In contrast, transmission electron microscopy (TEM) has proven to provide insight into particle size, structure, facets and defects.[24–26] Moreover, TEM can capture dynamic morphological changes and relate them to their catalytic activity under realistic environments.[27–29] Despite its high spatial resolution, conventional TEM techniques also have important limitations. Bright-Field Transmission Electron Microscopy (BF-TEM) images produce two-dimensional (2D) projection images of inherently three-dimensional (3D) objects, meaning that overlapping structures can hinder the direct interpretation of particle size, shape and position, particularly in densely loaded catalyst systems. In addition, the contrast in BF-TEM images arises not only from mass-thickness effects but also from diffraction contrast. As a result, particle visibility and contrast strongly depend on crystal orientation, which can complicate quantitative interpretation.

On the other hand, High-Angle Annular Dark-Field Scanning Transmission Electron Microscopy (HAADF-STEM) provides more straightforward Z-contrast imaging, where intensity scales approximately as a square with atomic number and linearly with sample thickness, enabling the distinction of heavy metal nanoparticles on light supports. Nevertheless, HAADF-STEM remains a projection technique, meaning that overlapping particles along the beam direction can lead to misinterpretation of particle size and dispersion.

Electron tomography (ET) can overcome this limitation by reconstructing 3D structures from a tilt series of 2D projection images. The obtained 3D model allows quantification of the distribution of the catalyst particles and detection of catalyst particles in the pores of porous materials.[30] Unfortunately, ET is an experimentally demanding technique, requiring long acquisition and reconstruction times, and is therefore typically only used to investigate a relatively small number of particles per sample. Consequently, the statistical representativeness of the analyzed dataset is most often limited, which is a critical drawback for the quantification of catalyst systems.

To overcome these limitations, catalyst materials have recently been investigated based on the detection of SEs in STEM instruments, by using dedicated detectors.[31–33] The higher acceleration voltages of STEM compared to SEM, enabled SE-based images with resolutions ranging from the nanometer scale to the atomic scale under suitable conditions.[34–36] The broad implementation of this technique remains limited because of the challenging instrumental setup, including interference with existing detectors and optics, and the need for strong extraction fields near the beam path.[37]

In this work, we demonstrate the potential of secondary electron electron-beam-induced current (SEEBIC) as a new route towards rapid, high-resolution characterization of a wide variety of catalyst materials. Rather than relying on conventional image contrast, SEEBIC detects the electrical response associated with the emission of secondary electrons, providing direct sensitivity to the surface topography of the specimen.[38] In SEEBIC, a dedicated TEM holder is used to detect the current that arises from holes generated by the emission of SEs upon interaction with the primary beam in STEM mode. This measured current is equal and opposite to the generated SE signal and can be mapped as a function of probe position to produce an image.[20,38,39] In this manner, HAADF-STEM and SEEBIC images can be acquired simultaneously, enabling direct comparison and correlation of the structural information obtained from the same region. Since SEs originate from near-surface regions of the samples, the SEEBIC image intensity is sensitive to variations in surface topography, as recently demonstrated for high-throughput investigation of plasmonic nanoparticles.[39–42]

Here, we applied SEEBIC to different families of catalyst materials. To evaluate the potential advantages of SEEBIC compared to conventional TEM techniques, we investigated several solid catalysts, divided in two classes of materials: supported catalysts and zeolite materials. For the supported catalysts, we focused on visualization of the Co metal nanoparticle dispersion and size in $Co/TiO_2$ , a relevant catalyst material for the $CO_2$ hydrogenation reaction.[43,44] Compared with conventional HAADF-STEM imaging, SEEBIC enabled a more direct and reliable characterization of the metal nanoparticles. Importantly, SEEBIC revealed the presence of cobalt clusters and nanoparticles that were not discernible in the corresponding HAADF-STEM images. Furthermore, the topographical contrast in SEEBIC images facilitated particle segmentation, enabling a more straightforward workflow for the automated analysis of particle size distributions.

In the class of the porous materials, zeolite A containing confined Pt nanoparticles, used for the conversion of $CO_2$ to CO,[45] and mesoporous silica SBA-15,[46] with or without addition or sulfonated zirconia, were studied. For the Pt containing zeolite, the combination of SEEBIC with ET enabled to determine that Pt nanoparticles were located only within the zeolite framework and not deposited on its external surface. In addition, SEEBIC provided direct visualization of the mesoporous structure of SBA-15, and partial pore blocking induced by $ZrO_2$, while also revealing features associated with the micropores and interconnections.

Overall, these results establish SEEBIC as a powerful complementary approach for nanoscale characterization of catalyst materials. Beyond providing high-resolution topographical contrast, SEEBIC reveals structural features that are difficult or impossible to identify reliably using conventional HAADF-STEM, while enabling straightforward and more reliable image segmentation and analysis. The ability to visualize metal nanoparticles, their location within porous structures, and features of the pore architecture within a single imaging approach opens new opportunities for statistically representative characterization of complex catalyst materials.

## Results and discussion

To evaluate the potential of SEEBIC as a generally applicable characterization technique for catalyst materials, we investigated a range of catalyst materials with varying morphologies and particle distributions. SEEBIC was systematically compared with several conventional TEM techniques focusing on the detection and quantitative characterization of these catalyst materials.

### Supported Catalyst Materials

We first characterized a calcined $Co/TiO_2$ anatase catalyst (Figure 1a) and aimed at visualization of the cobalt oxide nanoparticle dispersion as well as the measurement of the average cobalt oxide nanoparticle size. As shown in Figure 1b, BF-TEM images are affected by diffraction (Bragg) contrast, which complicates the identification and interpretation of the actual cobalt oxide particles. HAADF-STEM (Figure 1c) provides improved material contrast, but remains intrinsically a projection technique. Consequently, cobalt oxide nanoparticles located at different positions along the beam direction, for example on the top and bottom surfaces of the support, can be superimposed in the image, complicating the determination of their individual size, morphology, and spatial distribution.

Electron tomography overcomes this projection-related limitation by enabling the reconstruction of the 3D morphology (Figure 1d). This technique is however time-consuming and the resulting reconstruction can be affected by artefacts arising from the missing wedge.

These artefacts can reduce the accuracy with which small cobalt oxide particles are localized and resolved, particularly when the particles are embedded in or supported by a relatively thick support. Consequently, distinguishing individual cobalt oxide particles from the surrounding support can remain challenging and may require extensive post-processing and image analysis.

To distinguish cobalt oxide nanoparticles from the $TiO_2$ support, spectroscopic techniques such as energy-dispersive X-ray spectroscopy (EDX) can provide information on the elemental composition (Figure 1e). However, the relatively low signal-to-noise ratio of EDX maps can hinder the reliable identification and localization of small catalyst nanoparticles, particularly when their elemental signals are weak or overlap with those of other phases along the beam direction. On the other hand, the surface-sensitive SEEBIC signal (Figure 1f) selectively highlights particles located at the support surface, providing direct visualization of the catalyst dispersion. This aspect is particularly advantageous for supported catalysts, where particle overlap in projection can otherwise obscure the actual particle distribution.

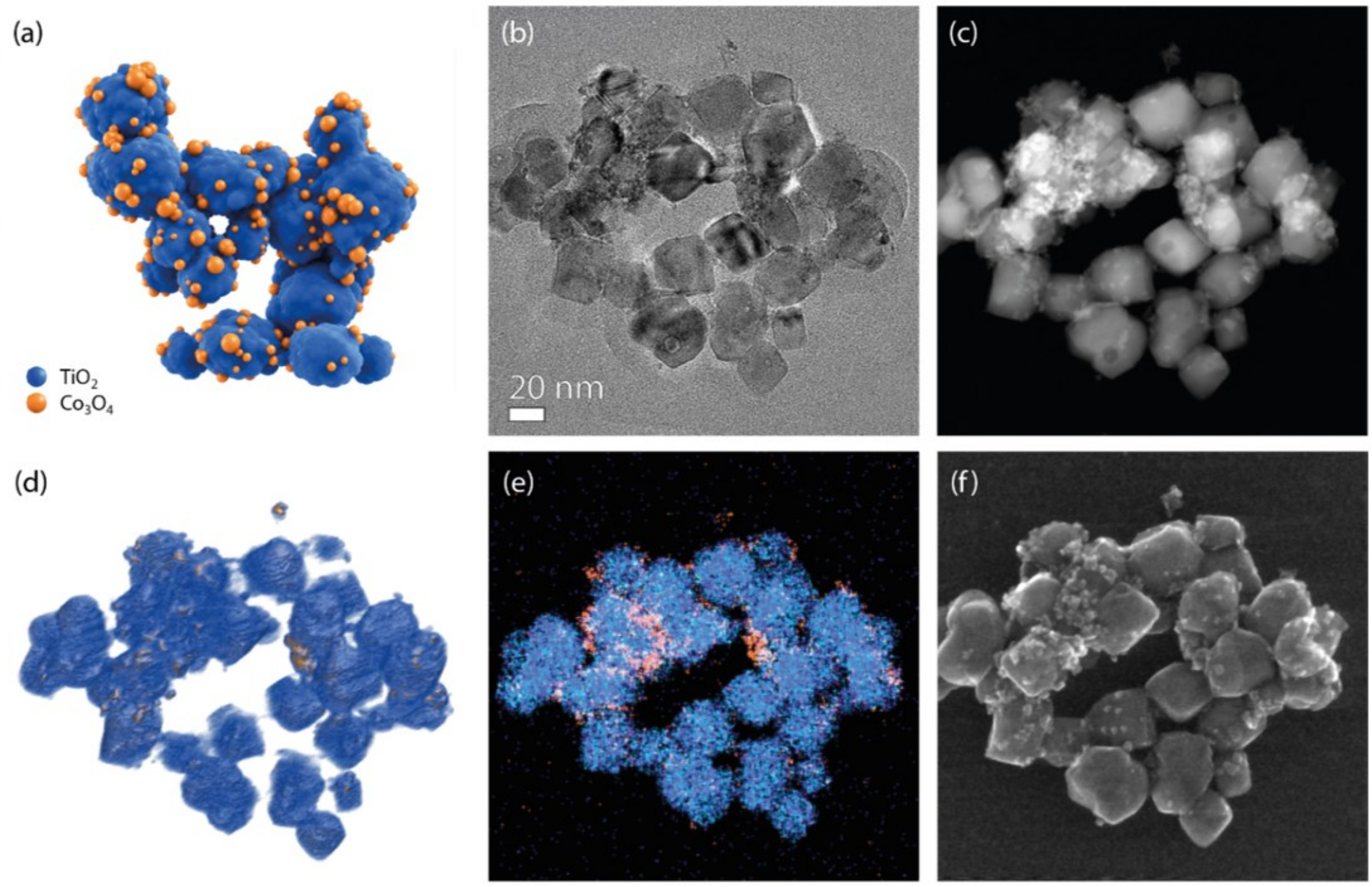

Figure 1: Schematic representation of a fresh 10 wt.% $Co/TiO_2$ catalyst, showing $Co_3O_4$ nanoparticles supported on $TiO_2$ anatase (a). Comparison of the different transmission electron microscopy (TEM) techniques: Bright Field TEM (BF-TEM) (b), High Angle Annular Dark Field Scanning TEM (HAADF-STEM) (c), electron tomography (d), Energy Dispersive X-ray spectroscopy (EDX) (e) and secondary electron electron beam induced current (SEEBIC) (f). Whereas BF-TEM suffers from diffraction contrast, the interpretation of HAADF-STEM images is limited due to overlapping structures. Electron tomography overcomes this limitation by reconstruction the 3D volume, but is relatively time-consuming. EDX can provide elemental contrast to distinguish $Co_3O_4$ nanoparticles from the $TiO_2$ support. However, limited signal-to-noise ratio and the projection nature of the elemental maps can complicate the interpretation of the spatial distribution of cobalt. In contrast, SEEBIC provides direct contrast between the catalyst and support, enabling a more straightforward interpretation of the catalyst morphology and spatial distribution.

When small metal(oxide) nanoparticles are dispersed on relatively thick metal oxide supports, their identification using conventional imaging techniques becomes particularly challenging. As illustrated in Figure 2, on a reduced $Co/TiO_2$ catalyst after testing in $CO_2$ hydrogenation at 250 °C at 21 bar for 72 h, several Co nanoparticles could be clearly detected in the SEEBIC image (Figure 2b), whereas they could not be distinctly resolved in the HAADF-STEM image (Figure 2a). This enhanced particle visibility is critical, since the size distribution of catalyst nanoparticles plays an important role in catalysis performance, a phenomenon known as structure sensitivity.[47–50]

Quantitative analysis requires not only high particle visibility, but also a contrast that allows individual particles to be reliably distinguished from the support and from one another. In principle, HAADF-STEM generally provides a more straightforward contrast mechanism that may facilitate intensity-based image segmentation. In supported catalyst materials, however, segmentation can be compromised by the projection of particles located at different depths within the support, resulting in overlapping particle contrast. The SEEBIC contrast is physically more complex, as the signal depends on factors including local surface geometry, edge effects, and charging.[51] For supported catalysts, automated segmentation of HAADF-STEM images often fail due to the superposition of the contrast of overlapping Co nanoparticles as well as those that appear superimposed while they are located at the top and bottom of the support. Nevertheless, because SEEBIC selectively probes particles at the support surface, the resulting image can provide a more distinct particle–background separation for these systems.

The human eye is highly effective at recognizing patterns and distinguishing structural features in microscopy images, making manual segmentation a natural starting point for image analysis. However, manual segmentation relies on individual interpretation and may therefore introduce variability between observers. To assess the consistency of human-based segmentation, multiple microscopists with different research backgrounds were asked to independently segment the same HAADF-STEM and SEEBIC images (Figure 2a and b).

Prior to segmentation, the SEEBIC images were denoised by a neural network[52] to improve the signal-to-noise ratio and facilitate particle identification. Although originally developed for SEM images, we found that the denoising model could also be applied to SEEBIC images, improving the signal-to-noise ratio by at least a factor two while preserving the relevant nanoparticle features. The applicability of the denoising procedure to SEEBIC was validated by confirming that it did not introduce significant changes of the local intensities (Figure S1). Alternatively, a longer exposure time can be used to improved signal to noise, but at the expense of throughput and potentially increased electron-beam exposure of the specimen.

The resulting segmentations were compared to evaluate inter-observer agreement for both imaging modalities. Figure 2c shows the size distributions obtained from the manual segmentation of the HAADF-STEM image by different microscopists (Figures 2a and S2). The results reveal substantial variability between observers, indicating that the resulting size distributions are highly dependent on individual interpretation and that the segmentation is not consistently reproducible across users.

In contrast, the size distributions in Figure 2d obtained from the manual segmentation of the SEEBIC images (Figures 2b and S2) show greater consistency between the different users, suggesting that SEEBIC enables a more accurate determination of the size distribution of catalytically relevant nanoparticles. Because HAADF-STEM images include information from the entire projected structure, the number of particles detected in such an image is higher (144 selected groups for HAADF-STEM), in comparison to SEEBIC, (108 particles detected in Figures S3-S4). This observation can be explained by considering the difficulty of segmenting overlapping particles. It is noteworthy that the particle size distribution derived from the SEEBIC images exhibits a slight shift towards smaller median equivalent diameters, decreasing from 5.3 nm in HAADF-STEM images to 4.4 nm in SEEBIC images. The detection of these smaller nanoparticles is particularly important, as they are expected to exhibit very low activity in Fischer–Tropsch synthesis. This observation highlights the added value of SEEBIC for obtaining a more accurate and comprehensive particle size distribution, as smaller nanoparticles that may have remained undetected using conventional HAADF-STEM imaging can be identified.

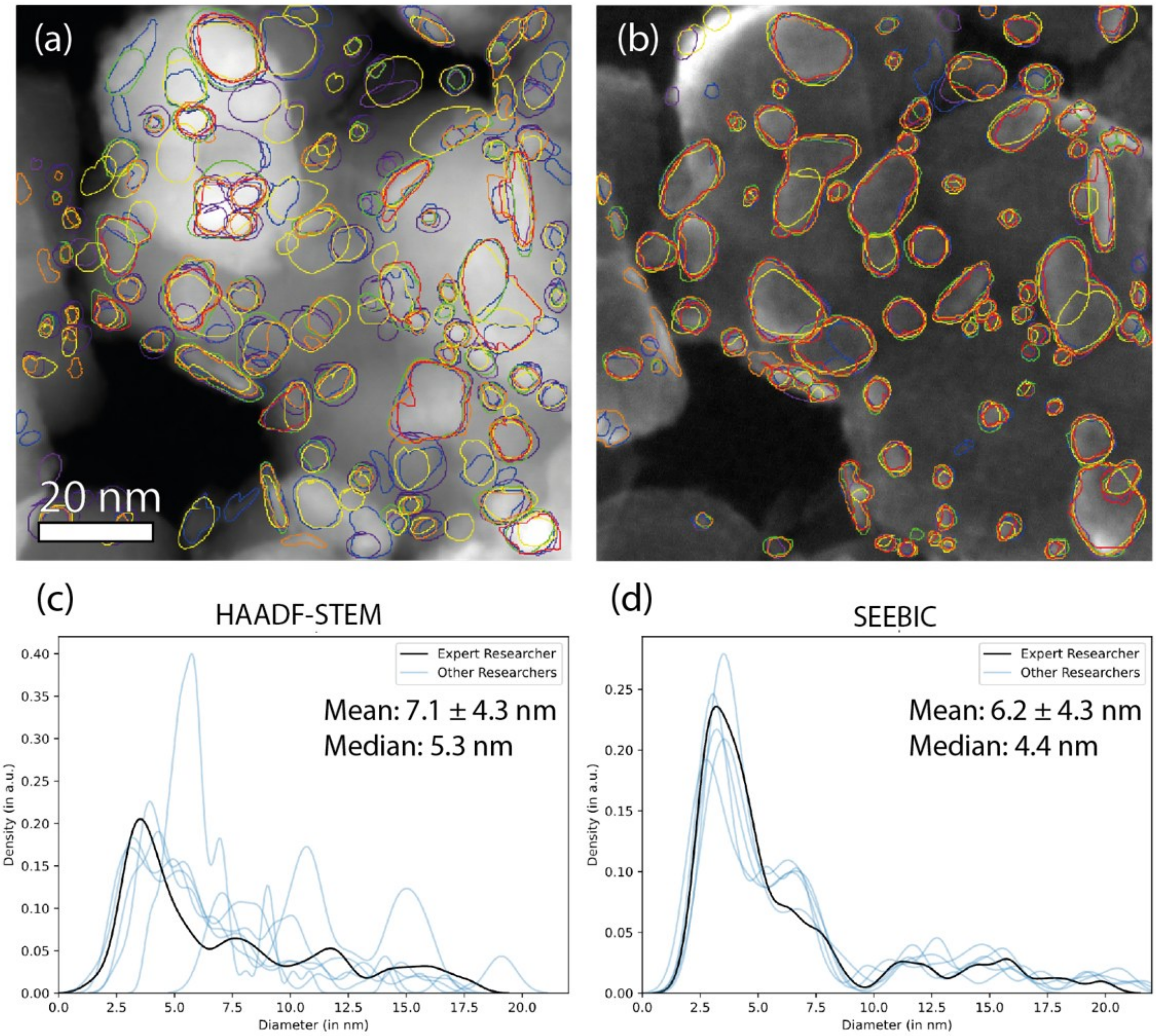

Figure 2: HAADF-STEM (a) and corresponding SEEBIC (b) images of a used 10 wt.% $Co/TiO_2$ after reduction at 250 °C and 72 h of $CO_2$ hydrogenation, showing Co nanoparticles supported on $TiO_2$ anatase, with indicated boundaries of the manually segmented particles by different microscopists. The SEEBIC image provides a more direct visualization of the 3D morphology of the catalyst material and allows for more consistent segmentation by different researchers. The obtained cobalt nanoparticle size distributions from the HAADF-STEM (c) and SEEBIC (d) image show that SEEBIC provides a more accurate determination of the size distribution of supported metal catalyst nanoparticles.

We conclude that SEEBIC facilitates the identification and segmentation of individual Co nanoparticles, providing a basis for semi-automated quantitative analysis of particle size and spatial distribution. To perform such analysis, state-of-the-art blob-segmentation models, were found not to be satisfactory (Figure S5). Therefore, we fine-tuned the models to detect approximately spherical objects by retraining the model[53] on 8 images and more than 900 metal nanoparticles were annotated. Although the resulting deep learning model did not detect all particles, it identified 50–70 % of the particles in a SEEBIC image, resulting in a semi-automatic labeling workflow which the model predictions can be combined with manual annotations to further increase the number of detected catalyst nanoparticles (Figure S6). In this manner, more than 1000 metal nanoparticles could be labelled in less than 1 h enabling efficient high-throughput analysis of nanoparticles.

Next, we used the semi-automated approach for a quantitative comparison of Co nanoparticle supported on $TiO_2$ anatase under calcined (Figures 3a-c and S7), and used in $CO_2$ hydrogenation after reduction at 250 °C (“250 °C used”, Figures 3d-f and S8), and at 450 °C (“450 °C used”, Figures 3g-i and S9). Figure 3 shows representative HAADF-STEM and SEEBIC images for each condition. Semi-automated segmentation identified 165, 1118, and 609 particles in the fresh, 250 °C used, and 450 °C used samples, respectively, for which the equivalent circular diameter was calculated. As shown in Figure 3j, the median equivalent circular diameter decreased from 7.8 nm to 4.4 nm after reaction, which is likely related to shrinkage upon reduction and fragmentation during the reaction.[54]

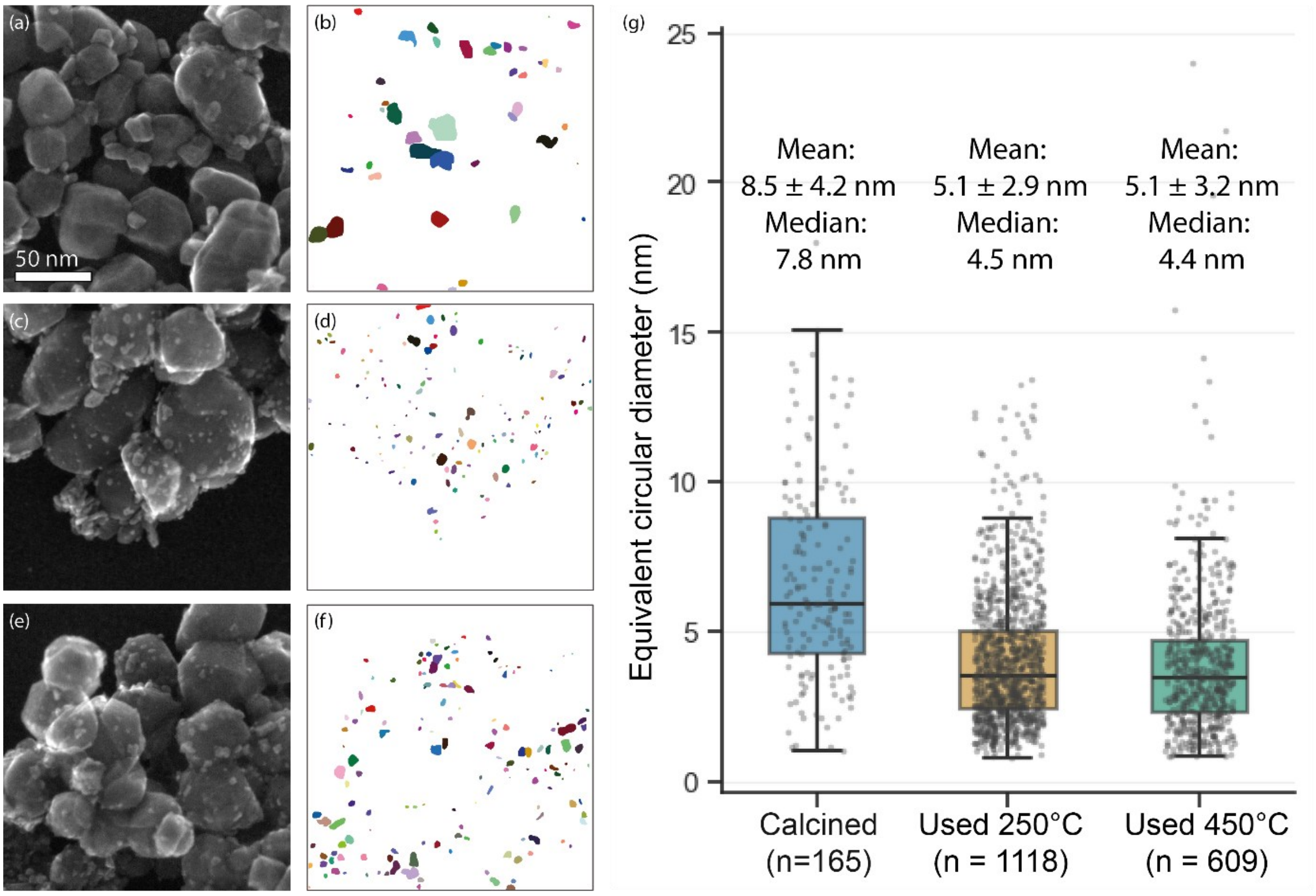

Figure 3: SEEBIC (a, c, e) images and corresponding segmentation (b, d, f) of 10 wt.% $Co/TiO_2$ anatase catalyst materials, fresh (a-b), and used in $CO_2$ hydrogenation (72 h at 250 °C and 21 bar(g) in a 3:1 $CO_2$:$H_2$), after reduction at 250 °C (used 250 °C, c-d) or at 450 °C (used 450 °C, e-f). The semi-automatic segmentation enabled the quantification of thousands of cobalt (oxide) nanoparticles in less than one hour. The obtained median equivalent nanoparticle circular diameter decreased from 7.8 nm to 4.4 nm, when comparing fresh catalyst and used catalyst (g).

## Zeolites and porous materials

Although metallic nanoparticles enhance the catalytic functionality of zeolites, their location within the zeolite pores or on the external surface significantly influences catalytic activity, selectivity, and stability. However, distinguishing between confined and externally located nanoparticles remains challenging using conventional 2D electron microscopy due to the projection nature of the images.

Figure 4 illustrates this for zeolite A, a microporous aluminosilicate. In the HAADF-STEM image (Figure 4a), the Pt nanoparticles appear as bright features due to Pt higher atomic number. However, using HAADF-STEM it was not possible to determine whether the Pt nanoparticles are located within the zeolite framework or on its external surface. On the other hand, SEEBIC image (Figure 4b) did not show any features at the external surface of the material, suggesting that the particles are embedded within the zeolite framework. This interpretation was confirmed by electron tomography (ET): both the volume rendering of the 3D reconstruction (Figure 4c, Movie S1) and the corresponding slice (Figure 4d) demonstrate that the Pt nanoparticles are indeed located within the zeolite.

Importantly, we conclude that the location of the nanoparticles relative to the external surface can be assessed from a single simultaneous acquisition of the HAADF-STEM and SEEBIC signal, whereas conventional HAADF-STEM requires a 3D reconstruction to resolve this ambiguity. For comparison, a typical electron tomography experiment, performed over a tilt range of +-75° with a 3° tilt increment and a beam current of 50 pA, requires an electron dose of approximately $2.4 \text{ x } 10^4$ $e/Å^2$, while SEEBIC imaging can be performed with an electron dose below $1.0 \text{ x } 10^4$ $e/Å^2$ after optimization of the dwell time and accelerating voltage. It is also important to note that electron tomography typically allows to investigate only one region per hour, whereas SEEBIC imaging enables the investigation of approximately 30 particles within the same time period. By reducing both acquisition time and electron dose, SEEBIC therefore represents a promising alternative to ET, particularly for sensitive frameworks and towards high-throughput measurements.

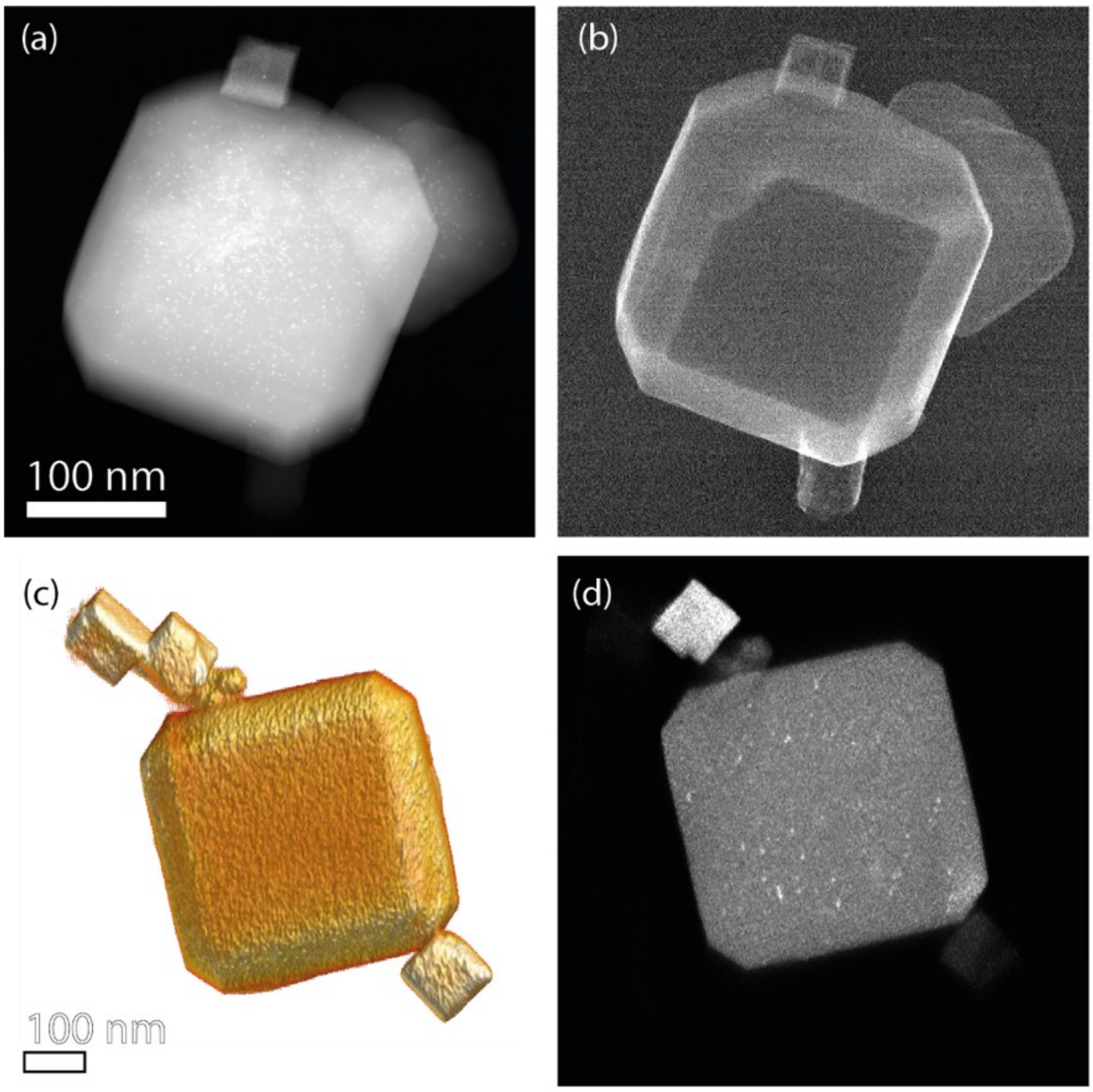

Figure 4: HAADF-STEM (a) and SEEBIC (b) image of zeolite A, a microporous aluminosilicate, containing Pt nanoparticles. The Pt nanoparticles are located within the zeolite framework, since no Pt nanoparticles are observed at the surface in the SEEBIC image. ET confirmed this observation. The volume rendering (c) and the slice through the reconstruction (d) demonstrate that the Pt nanoparticles are embedded in the zeolite. Movie S1 shows a volume rendering of the 3D reconstruction and the slices through the reconstruction.

For other catalytic processes, such as the conversion of polymers, the micropores of the zeolites might be too small.[14] Bulky polymers cannot reach the active sites of the catalyst material and consequently the long polymer chains cannot be broken into smaller and more valuable molecules.[55] To overcome these diffusion constraints, mesoporous materials featuring larger pore diameters have been explored as suitable catalyst supports. Among these materials, SBA-15 exhibits an ordered mesoporous structure composed of uniform hexagonally arranged cylindrical channels, offering high surface area, and enhanced accessibility for large polymer-derived intermediates. SEEBIC images clearly reveal the mesoporous channel structure at the surface of the SBA-15 particles (Figure 5). In addition to the primary, straight cylindrical channels, interconnection pores between adjacent channels are observed (Figure 5f). These interconnecting pores are expected to influence molecular diffusion through the SBA-15 framework by providing additional pathways between neighboring mesoporous channels. These structural features cannot be detected in the corresponding HAADF-STEM images, highlighting the sensitivity of SEEBIC to the surface pore structure.

It is well established that the pore structure of SBA-15 is more complex than the idealized model of hexagonally arranged cylindrical pores. Nitrogen adsorption data indicate the presence of additional porosity that contributes to the measured specific surface area.[56–58] In addition to the ordered mesoporous channels (~ 3.8 nm), microporosity within the silica walls (< 1 nm) has been reported and is expected to contribute to the overall pore volume and surface area. To characterize the pore structure of the SBA-15 material investigated in this manuscript, nitrogen physisorption measurements were performed (Figure 5c), and the pore size distribution was determined using Density Functional Theory (DFT).[14] DFT-based analysis of nitrogen adsorption provides a molecular-level description of that gas-surface interactions and enables the characterization of pore size across both micro- and mesopore ranges. Although nitrogen physisorption provides valuable information on the pore size distribution and pore volume, it does not provide spatial information on the location or connectivity of the pores within the material or at the surface.

In Figure 5 it is demonstrated that SEEBIC images show the porosity at the surface. At higher magnification (Figure 5e-f), variations in intensity can also be observed within the silica walls. These observations become even more pronounced after denoising by neural network (Figure 5f).[52] The local intensity variations allow automatic segmentation via intuitive pixel classification (Figure 5g).[59] Figure 5g shows the result of the segmentation of the meso- and micropores. For the mesopores, an average median pore width of 3.6 nm (standard deviation $\sigma$ = 1.3 nm) is calculated, consistently with the $N_2$ physisorption results.

In the segmented image of the micropores, many spherical-like pores are observed. As a descriptor, the circularity of the objects was calculated as $4\pi A/P^2$, where A is the projected area and P is the perimeter of the object. A perfect circle has a circularity value of 1, with increasingly irregular or elongated objects exhibiting lower values. For further analysis, only pores with a high circularity (> 0.75) are considered.

Figure 5h shows the result after filtering the pores with high circularity. The detected spherical features in Figure 5h have an average equivalent diameter of 1.1 nm ($\sigma = 0.5$ nm), and therefore most likely representing the micropores in the mesoporous walls. The micropores in the silica walls can be explained by the penetration of hydrophilic poly(ethyleneoxide) chains of the triblock copolymer in the silica wall.[16] The combined histogram for the pore sizes of different images and locations is shown in Figure 5d. The pore-size distribution obtained from the SEEBIC images (Figure 5d) is in good agreement with the nitrogen physisorption measurements (Figure 5c). Although additional pores between 1 and 2 nm are observed in the SEEBIC images, the general agreement demonstrates that SEEBIC not only provides information on the presence and size of different pore populations, but also enables their direct visualization at the surface. In particular, both mesopores and micropores can be spatially resolved, providing information on their distribution within the silica structure that cannot be obtained from bulk nitrogen physisorption measurements alone.

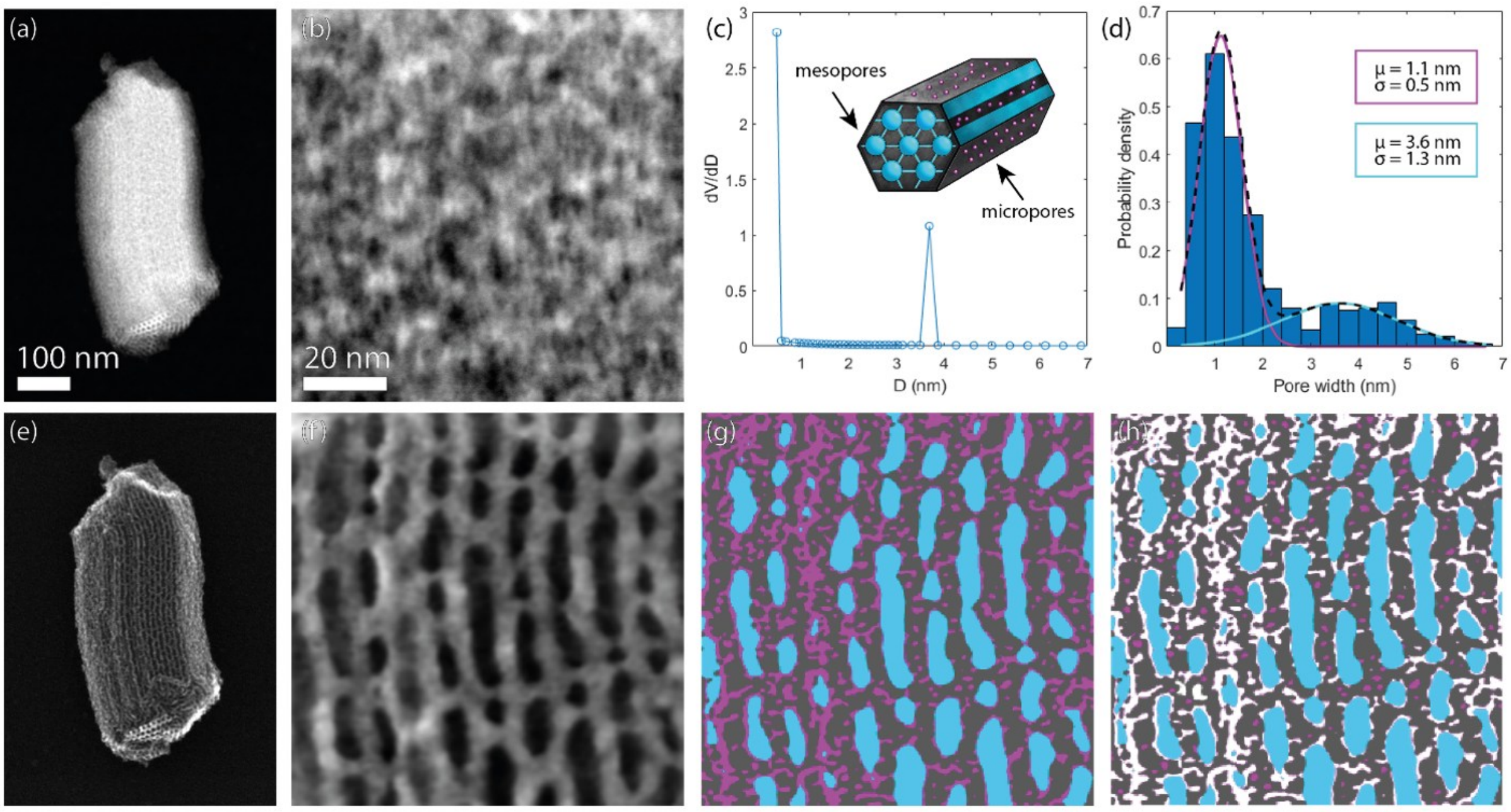

**Figure 5**: HAADF-STEM (a, b) and SEEBIC (e, f) images of SBA-15 show the presence of the mesoporous channels. The SEEBIC images (e, f) show clearly the hexagonally arranged

cylindrical pores and interconnections, whereas these structural features cannot be detected in the corresponding HAADF-STEM images. Nitrogen physisorption measurement of SBA-15 (c) and inset of a schematic figure of SBA-15 (c). Pore-size distribution obtained from the denoised SEEBIC images (d). Segmentation of (g) using intuitive pixel classification, showing the cross-sections of the mesopores (blue) and micropores within the silica walls (pink). The final segmentation was obtained by applying a circularity filter, retaining only features with a circularity > 0.75 (h).

To introduce catalytic functionality, sulfated zirconia was incorporated into the SBA-15 mesoporous channels, creating acidic active sites within the mesoporous structure.[13,55] The presence of $ZrO_2$ is indicated by the enhanced intensity in the HAADF-STEM images, which originates from the higher atomic number of zirconium compared with silicon and oxygen in the SBA-15 framework (Figure 6a-c), and EDX measurements (Figure S11). Simultaneous acquisition of the SEEBIC image (Figure 6d) resolves the mesoporous channels at the particle surface. Correlation of the HAADF-STEM and SEEBIC images indicates that the $ZrO_2$ is preferentially located within the mesoporous channels, demonstrating its incorporation into the SBA-15 pore network. In addition, $ZrO_2$ is observed at the external surface of the material, where the surface deposits partially block the pore openings of the SBA-15 framework (Figure 6f).

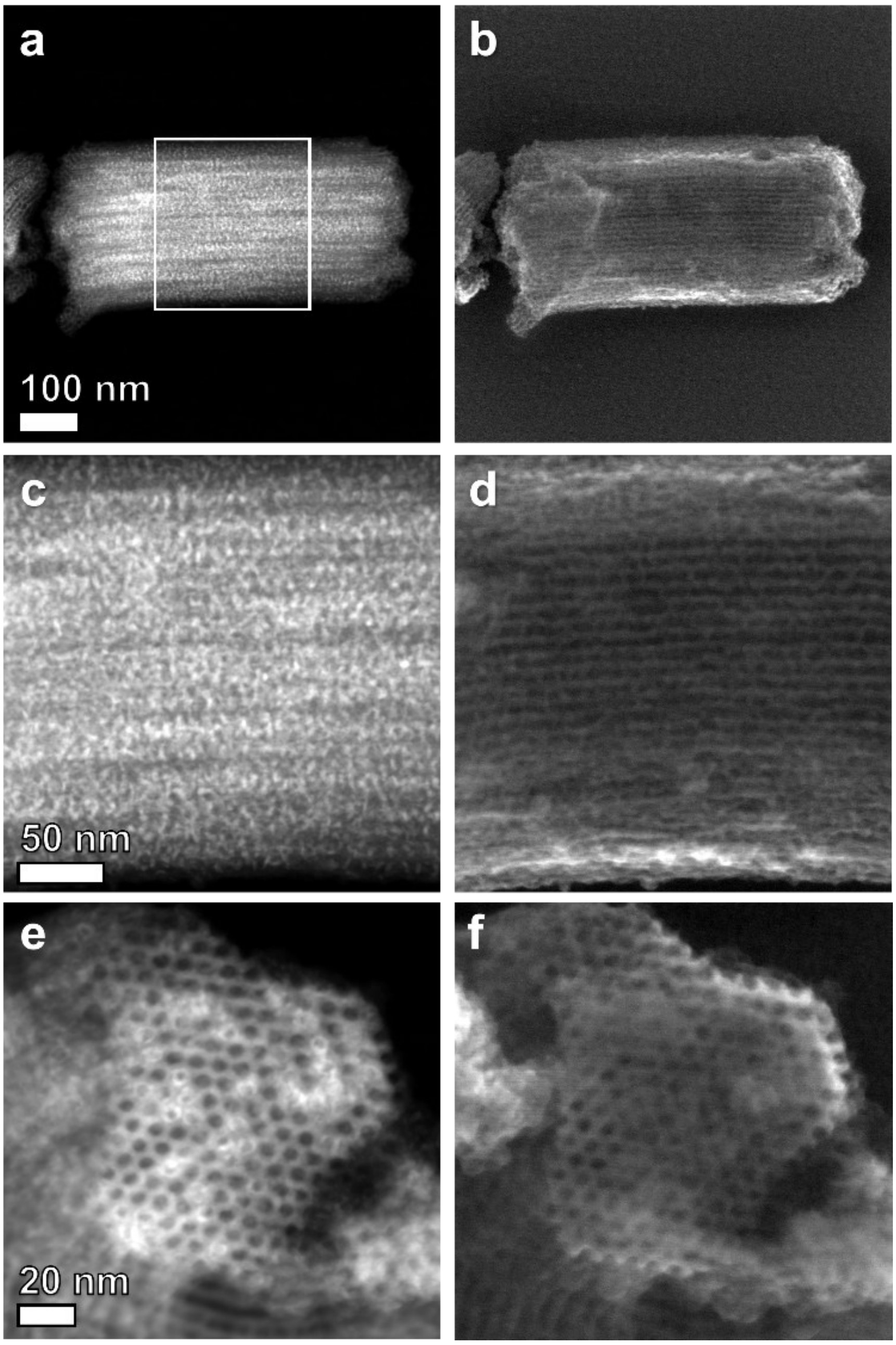

**Figure 6:** HAADF-STEM (a, c, e) and SEEBIC (b, d, f) images of SBA-15 functionalized with sulfonated zirconia. The presence of $ZrO_2$ is observed by the increased intensity in the HAADF-STEM images originating from the higher Z number of Zr. The images show that $ZrO_2$ is present at the surface (partially) blocking the pores openings (e-f).

## Conclusion

In this work, we demonstrated SEEBIC as a complementary electron microscopy approach for the nanoscale characterization of catalytic materials. In contrast to conventional TEM and STEM imaging, which primarily provide 2D projections of the specimen, SEEBIC provides surface-sensitive contrast that enables structural features at the sample surface to be visualized.

Our results show that in comparison to conventional (S)TEM approaches, the SEEBIC method enables a superior identification of individual supported metal(oxide) nanoparticles, including their size, morphology, position, and spatial distribution. Combined with image denoising and semi-automated segmentation, this approach enables a quantitative analysis of large particle populations which can be of great use to interpret structure-property connections during catalysis. For porous materials, SEEBIC provided complementary information on the location of metal and metal oxide nanoparticles relative to the external and internal surfaces of zeolite crystals. Furthermore, the surface-sensitive contrast enabled visualization of surface-accessible pore structures, highlighting the potential of SEEBIC for investigating the accessibility and architecture of porous materials.

Overall, these results demonstrate that SEEBIC provides quantitative structural information that is of crucial importance to obtain a local, but statistically comprehensive description of the nanoscale structure of both supported metal catalysts and porous catalysts.

## Acknowledgements

R.G. acknowledges the support of a FWO fellowship under award 12A1V25N. D.E. De Vos acknowledges ERC CaZeo (ID 101200736). B.M.W. acknowledges financial support from the Advanced Research Center for Chemical Building Blocks, ARC CBBC, which is co-founded and co-financed by the Dutch Research Council (NWO) and the Netherlands Ministry of Economic Affairs and Climate Policy. The authors acknowledge Jelle Bos (UU), En Chen (UU), Joyce Kromwijk (UU), Nicolette Maaskant (UU), Sebastian Rejman (UU) and Chunning Sun (UU) for analysing the N2 physosorption data. The work is supported by European Horizon ERC SEEBIC (grant ID 101286594).

## Declaration of conflicts of interest

The authors declare no conflicts of interest.

# Materials and Methods

## Co nanoparticles supported by $TiO_2$

Based on the method reported by Eschemann et al.,[60] Co-based catalysts supported on pure anatase were synthesized using the incipient wetness impregnation method. Anatase $TiO_2$ extrudates were ground and sieved to obtain a particle size fraction of 125–212 μm. The sieved $TiO_2$ was transferred to a round-bottom flask (100 mL) with a septum and dried under vacuum at 120 °C for 1 h, while continuously stirred using a stirring bean (300 rpm). A Co precursor solutions was prepared for impregnation by dissolving 4.0 g of $Co(NO_3)_2 \cdot 6H_2O$ in 4 mL of deionized water to get a final concentration of 1 g/mL. After releasing the vacuum from the flask, the precursor solution was added dropwise to the dried $TiO_2$ support using a syringe and needle while stirring at 500 rpm. After the addition of each drop, the sample was homogenized until no visible agglomerates remained. After complete addition of the precursor solution, the impregnated sample was dried in a muffle oven at 60 °C for 16 h. Calcination was carried out in a plug-flow reactor (Figure 4A) under a fluidizing nitrogen flow. The samples were first dried at 80 °C for 2 h under a $N_2$ flow of 1000–1500 mL/min, followed by heating to 350 °C at 5 °C/min and calcination at this temperature for 2 h under the same fluidizing nitrogen flow. [61] To achieve the desired 10 wt.% Co loading, a second impregnation and calcination was carried out following the same procedure.

200 mg of the calcined catalyst would be loaded in a stainless steel reactor together with 1 g of Zirblast B80 as a diluent. The catalysts were first reduced in a 50% $H_2/N_2$ atmosphere for 2 hours at atmospheric pressures and 250 °C (used-250) or 450 °C (used-450). The reduced catalysts were then used in the $CO_2$ hydrogenation reaction for 72 h at 250 °C and 21 bar(g) in a 3:1 $CO_2$:$H_2$ molar ratio atmosphere. After the reaction, the used catalysts were stored in air and separated from the diluent before being measured in the electron microscope.

## Pt in zeolite A

The synthesis of platinum loaded zeolite A (LTA topology) was based on Wu *et al*.[62] Sodium aluminate (6.0 g) and sodium hydroxide (4.7 g) were dissolved in Milli-Q water (62.0 mL), followed by addition of Cab-O-Sil M5 (3.2 g) in a polypropylene bottle (250 mL). This gel was vigorously homogenized by an orbital shaker for 10 min, followed by magnetic stirring in an oil bath at 600 rpm and 60 °C for 3 h. Subsequently, a solution of the noble metal precursor [200 mg $Pt(NH_3)_4(NO_3)_2$] in Milli-Q water (10.0 mL) was added dropwise. Next, the gel was homogenized for 1 h at 60 °C. Afterwards, the temperature was raised to 100 °C and the mixture was magnetically stirred for 16 h at 400 rpm. The solids were then washed with Milli-Q water via repeated centrifugation (5000 rpm) and decantation cycles until the pH of the rinse liquid was lower than 9. The resulting solids were dried overnight at 100 °C and then granulated by collecting the sieved fraction (250 – 500 µm). Subsequently, the zeolite was calcined in flowing $O_2$ at 400 °C (1 °C $min^{-1}$) for 4 h, followed by reduction in flowing $H_2$ at 350 °C (1 °C $min^{-1}$) for 4 h.

## SBA-15 and SBA-15 + $ZrO_2$

The Santa Barbara Amorphous-15 (SBA-15) material was synthesized using the triblock copolymer poly(ethylene glycol)-block-poly(propylene glycol)-block-poly(ethylene glycol) (Pluronic P123, Sigma Aldrich) as template. A single batch of SBA-15 material was used for the deposition of sulphated zirconia (S-ZrO2) in the second phase. 18 g of P123 was dissolved in 540 ml ultrapure water (Milli-Q) and 90 ml HCl (37 wt.%, Merck), while stirring at 300 rpm. Tetraethyl orthosilicate (TEOS, 98 %, Merck) was used as silica source. 42 ml of TEOS was added to the mixture. The mixture was aged at 40 °C for 20 h, while stirring at 300 rpm. Afterwards the mixture was further aged at 100 °C for 24 h. The mixture was filtered under vacuum and washed with additional ultrapure water, until the filtrate had a neutral pH. The residue was dried at 120 °C for 12 h and calcined at 650 °C for 5 h with a ramp of 2.5 °C $min^{-1}$. A series of sulphated zirconia on SBA-15 materials were synthesized by an incipient wetness impregnation (IWI) method using $Zr(SO_4)2 \cdot 4H_2O$ (98+ %, Sigma Aldrich). The materials were prepared with different weight loadings of $Zr(SO_4)$, namely 20, 33, 43 and 50 wt.%. For these materials, 0.47 g, 0.93 g, 1.40 g and 1.87 g $Zr(SO_4)_2 \cdot 4H_2O$ were used, respectively. The $Zr(SO_4)_2 \cdot 4H_2O$ salt was dissolved in 1.2 mL ultrapure water. The solution was used for impregnation of 1.5 g SBA-15. The impregnated SBA-15 was dried at 120 °C for 12 h and calcined at 650 °C for 5 h with a ramp of 2.5 °C $min^{-1}$.

## Sample preparation

SBA-15 and Pt in zeolite A powders were dispersed in ethanol, sonicated for 3 min and drop casted on a TEM grid. The excess of solution was removed by filter paper.

The $Co/TiO_2$ catalyst materials were dispersed in ethanol, sonicated for 3 min and drop casted on a TEM grid. The excess of solution was removed by filter paper. The sample was cleaned in activated charcoal and ethanol to minimize the buildup of carbon contamination during data acquisition that could hinder surface imaging.[63]

## Transmission electron microscopy

High-angle annular dark-field scanning electron microscopy (HAADF-STEM), Energy Dispersive X-ray Spectroscopy (EDX) and electron tomography (ET) experiments were performed using an Osiris Tecnai transmission electron microscope and an aberration-corrected Titan transmission electron microscope (Thermo Fisher Scientific) operated at 200 kV.

## Secondary electron electron beam induced current

Secondary electron electron beam induced current (SEEBIC) imaging [20,38] was performed to obtain high-resolution surface-sensitive images. SEEBIC detects the current produced when secondary electrons leave the sample during scanning. Similar to scanning electron microscope (SEM), the primary electrons inelastically interact with the material and generate secondary electrons. Their escape causes the replacement charge (holes) to flow through the sample, which is detected, amplified and converted pixel-by-pixel into an image sensitive surface and structural information with high spatial resolution.

The SEEBIC experiments were performed using an aberration-corrected Thermo Fisher Themis Z transmission electron microscope operated at an acceleration voltage of 200 kV, with a beam current of 500 pA. A custom-made specimen holder was used for electrical contacting of a sample and detection of the SEEBIC signal. SEEBIC and high-angle annular dark-field scanning transmission electron microscopy (HAADF-STEM) signals were acquired simultaneously with a dwell time of 100 µs. No image filtering was applied during post-processing. No image filtering was applied during post-processing.

## Neural-network-based image denoising

SEEBIC images were denoised using a convolutional neural network (CNN)-based denoising method developed for electron microscopy images.[52] The model was originally developed to reduce stochastic and deterministic image distortions arising during electron microscopy image acquisition, while preserving relevant structural information. In the present study, the high-resolution SEM pretrained model was applied to the acquired SEEBIC images to improve the signal-to-noise ratio prior to nanoparticle segmentation. Because the denoising model was originally developed for SEM images rather than SEEBIC data, its applicability to SEEBIC images was evaluated before subsequent quantitative analysis. The effect of denoising on nanoparticle morphology and size measurements was assessed by comparing the relevant image features before and after denoising (Figure S4). As no features appears, we can affirm that the model does not introduce any change in the relative intensities and does not introduce hallucinated structures. The denoised images were subsequently used for nanoparticle identification and segmentation.

### Segmentation for supported metal catalysts

Manual segmentation was performed in Fiji, by drawing a freehand selection around the recognized catalyst particles.[64] For the automatic segmentation procedure, state-of-the-art blob segmentation models were found to be insufficient for the reliable detection of metal nanoparticles. Therefore, the Cellpose model[53] was fine-tuned to detect approximately spherical objects using a training dataset consisting of eight images, in which more than 900 metal nanoparticles were manually annotated. Although the resulting deep learning model did not detect all particles, it successfully identified approximately 50–70 % of the nanoparticles in a SEEBIC image. Consequently, a semi-automatic labelling workflow was established, in which model predictions were combined with manual annotations to increase the total number of detected catalyst nanoparticles.

### Segmentation for porous materials

The local intensity variations within the silica walls in the SEEBIC images were used for automated segmentation based on pixel-intensity classification.[59]